# VQViP: An Integrated Platform for Structure Visualization, Analysis, and Plotting of VASP and Quantum ESPRESSO Calculations

*Rajkamal Anand*

*Institute of Advanced Aerospace Technology, Seoul National University, Gwanak-gu Gwanak-ro 1, Seoul 08826, Republic of Korea*

## Abstract

VQViP is an integrated graphical platform developed for atomic structure **Vi**sualization, computational data analysis, and scientific **P**lotting of **V**ASP and **Q**uantum ESPRESSO calculations. The software employs a modular architecture that separates computational data extraction and numerical processing from graphical representation, enabling independent post-processing without requiring the original simulation packages to be installed. Atomic structures can be visualized using ball-and-stick and polyhedral representations, with facilities for atomic coordinate editing, lattice manipulation, supercell construction, and geometrical measurements. Three-dimensional (3D) visualization is implemented through the native CPU-based rendering engine, *Kathir*, which combines analytic ray casting and triangle rasterization for rendering atomic structures, coordination polyhedra, volumetric isosurfaces, and bond-aligned orbital geometries. The scientific plotting framework supports TDOS and PDOS, electronic band structures, phonon dispersion, nudged elastic band energy profiles, ab initio molecular dynamics trajectories, and mechanical properties. Computational output files and preprocessed numerical datasets can be directly imported for graphical analysis, with Fermi-level referencing for electronic structure calculations. Individual graphical elements, including axes, curves, legends, labels, tick marks, and fonts, can be interactively modified through the graphical user interface. Multiple scientific plots and structural images can be arranged within a common figure composition environment for high-resolution graphical export. By integrating atomic-scale visualization, computational data analysis, and customizable scientific plotting, VQViP provides a unified platform for the interpretation and publication-quality graphical representation of first-principles simulation results.

VQViP software metadata

| | |
|---|---|
| Current software version | VQViP v1.0 (27 November 2026, designated as a pre-release on GitHub). |
| Permanent link to executables | https://github.com/rajkamal3snu/VQViP/releases/tag/VQViPv1.0 |
| Software license | MIT License. Bundled third-party libraries retain their respective licenses. |
| Computing platforms and operating systems | Windows x64 and Linux x86_64. The Linux application was successfully launched on a CentOS 7 HPC system with glibc 2.17. |
| User documentation | VQViP website and installation and usage guide. |

# 1. Introduction

The Vienna Ab initio Simulation Package (VASP)[1] and Quantum ESPRESSO (QE)[2] are widely used in computational materials science to characterize interatomic interactions[3,4], map electron densities[5], evaluate conductivity [6,7], and compare the energies of different atomic configurations[8–11]. Interpreting these results often requires relating a calculated property to the underlying atomic structure. The 3D views reveal local coordination and structural distortions, while scientific plots show how electronic energies and vibrational frequencies vary across the Brillouin zone, how energy changes along a reaction pathway, how atoms move over time, and how a material responds to strain.

A wide range of scientific visualization and plotting software, including freely available, open-source, and commercially licensed applications, has been developed to facilitate the interpretation of computational and experimental data. In the field of atomic-scale visualization, VESTA[12], Avogadro[13], XCrySDen[14], and OVITO[15] provide graphical environments for representing crystal and molecular structures, coordination polyhedra, volumetric datasets, local bonding environments, and atomistic simulation trajectories. Commercial software packages, such as BIOVIA Materials Studio[16] and CrystalMaker[17], offer additional environments for structural modeling, 3D visualization, and materials-property analysis. Similarly, freely available scientific plotting tools, including Gnuplot[18] , MC’s PlotXY[19] , and Matplotlib[20] , provide facilities for numerical data representation, post-processing, and graphical customization, whereas commercial packages, such as Origin[21] and MATLAB[22] , offer extensive capabilities for numerical analysis, scientific plotting, and graphical presentation. Although these software packages address diverse aspects of scientific visualization and data analysis, the comprehensive interpretation of first-principles calculations frequently requires the combined examination of atomic configurations, electronic structures, volumetric properties, reaction energetics, vibrational characteristics, and time-dependent physical quantities. This motivates the development of an integrated graphical environment that connects atomic-scale visualization, computational data processing, numerical analysis, and interactive scientific plotting.

In addition to general-purpose visualization and plotting software, several specialized computational tools have been developed to facilitate the extraction, processing, and analysis of data generated by first-principles calculations. VASPKIT[23] provides a comprehensive framework for VASP calculations, incorporating input file preparation, electronic structure analysis, and the evaluation of various materials properties. Sumo[24] provides command-line utilities for processing and plotting electronic band structures, density of states (DOS), and other properties obtained from periodic *ab initio* calculations. Similarly, PyProcar[25] offers Python-based functionalities for the analysis and visualization of electronic band structures, orbital projections, spin textures, and Fermi surfaces. Recently, VQkit[26] has been developed as a unified pre- and post-processing framework for VASP and QE, incorporating cross-code structural conversion, automated input preparation, standardized data extraction, and quantitative evaluation of materials properties. While these specialized tools provide efficient computational data-processing and analysis capabilities, interactive visualization, graphical customization, and figure composition often constitute additional stages of the post-processing workflow. Establishing a direct connection between computational data processing and interactive graphical analysis can therefore reduce the need for intermediate file conversions and repeated modifications of plotting scripts. In this context, VQViP has been developed as an independent graphical platform that can also operate in conjunction with VQkit, providing a complementary environment for atomic-scale visualization, scientific plotting, physical-property analysis, and publication-quality figure preparation.

In this work, we introduce VQViP, an integrated desktop platform developed for atomic structure **Vi**sualization, and computational data **P**lotting of **V**ASP and **Q**E calculations. The software employs a modular architecture integrating computational data processing, 3D visualization, interactive plotting, and figure composition within a unified graphical environment. The structural visualization module supports atomic coordinate editing, lattice manipulation, supercell construction, coordination polyhedra, and geometrical measurements. The 3D visualization is implemented through *Kathir*, a scientific rendering engine that combines CPU-based analytic ray casting and triangle rasterization for representing atoms, bonds, polyhedra, volumetric isosurfaces, and analytical orbital geometries. The scientific plotting framework supports electronic band structures, total and projected density of states (PDOS), phonon dispersion, NEB energy profiles, AIMD-derived quantities, and mechanical properties. Through these capabilities, VQViP establishes a unified computational post-processing platform for the physical interpretation, quantitative analysis, and graphical representation of first-principles simulation results.

# 2. Software architecture and implementation

VQViP is a modular desktop application that integrates computational data processing, atomic structure visualization, scientific plotting, and figure composition within a single graphical user interface (GUI). Written in Python, VQViP uses PySide6[27] to build the GUI with Qt[28], NumPy[29] and SciPy[30] supporting numerical operations. The 3D visualization is implemented through the integrated native rendering engine, *Kathir*. **Figure 1** shows the general architecture and relationships between computational data sources, data-processing interfaces, visualization modules, scientific plotting utilities, and graphical output facilities of VQViP. The modular organization separates computational data handling from graphical representation, allowing structural, electronic, volumetric, vibrational, and dynamical datasets to be processed according to their respective physical and numerical characteristics.

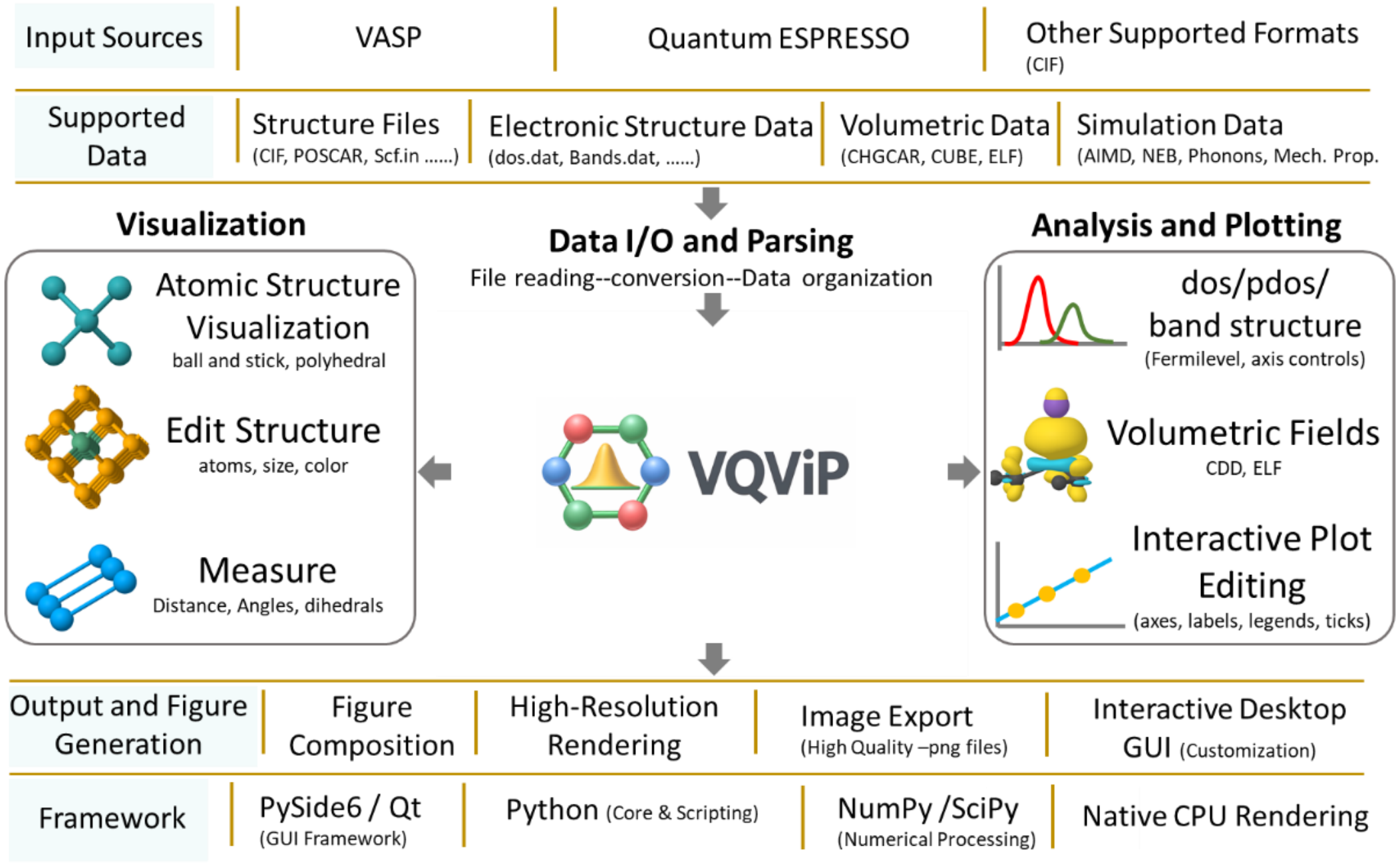

***Figure 1.*** *General software architecture and computational workflow of VQViP. The modular framework integrates computational data input and processing, 3D atomic structure visualization, structural manipulation, geometrical measurements, electronic structure plotting, volumetric field visualization, and interactive graphical editing.*

## 2.1. Computational data input and processing

VQViP incorporates dedicated data-processing interfaces for reading structural and numerical information generated by VASP and QE. The input data are broadly classified into structural configurations, electronic structure data, volumetric fields, atomic trajectories, and other calculated physical properties. In addition to native computational file formats, the software supports preprocessed numerical datasets and standard structural exchange formats, such as the crystallographic information file. For periodic systems, atomic structures are described by lattice vectors, elemental identities, and atomic positions expressed in fractional or Cartesian coordinates. Volumetric quantities are represented by numerical values distributed over 3D grids associated with the simulation cell, whereas electronic, vibrational, energetic, and dynamical quantities are organized into numerical arrays suitable for graphical analysis. The separation of data extraction from graphical representation enables the visualization and plotting modules to operate on physical quantities rather than directly on the textual organization of computational output files.

## 2.2. Graphical user interface

VQViP uses PySide6, the Python bindings for Qt, to provide dedicated graphical workspaces for atomic structure visualization, computational data analysis, scientific plotting, and figure preparation. The structure visualization workspace combines an interactive 3D view with a table of atomic coordinates, property panels, and toolbars for manipulating structures and measuring geometric features such as bond lengths and angles. The property panels display atomic coordinates, lattice parameters, and computational input details and provide controls for visualization settings. Users can inspect the local environment of an atom in the 3D view and refer to its numerical coordinates and the unit-cell dimensions when interpreting structural measurements.

In the scientific plotting workspace, individual graphical elements can be interactively selected and modified. This approach enables the adjustment of axis ranges, labels, legends, fonts, line properties, tick marks, and plot boundaries without requiring direct modification of plotting scripts. The graphical interface is therefore designed to support both exploratory visualization and the preparation of publication-quality scientific figures.

## 2.3. Scientific rendering engine

*Kathir*, the 3D rendering engine in VQViP, combines analytic ray casting with triangle rasterization. It renders atoms as spheres and bonds as finite cylinders by calculating where viewing rays intersect their surfaces. It rasterizes triangle meshes for coordination polyhedra, volumetric isosurfaces, and surfaces derived from analytical orbital models. The marching cubes algorithm extracts volumetric isosurfaces from 3D scalar fields.

Both rendering methods use a shared depth buffer to identify the nearest opaque surface at each image sample. The renderer then blends visible translucent mesh fragments from back to front. It supports orthographic and perspective projections, surface shading, and PNG export. Interactive previews and default image exports are generated on the CPU without requiring an OpenGL context.

## 2.4. Integration with VQkit

VQViP can operate independently or in conjunction with VQkit, a pre- and post-processing framework for VASP and QE. VQkit supports input preparation, structure conversion, numerical data extraction, and quantitative analysis. When both applications are installed, users can open supported datasets processed by VQkit in VQViP for graphical inspection, interactive plotting, and figure preparation. In standalone operation, users can import supported computational data directly into VQViP.

Parser validation covers selected VASP and QE output formats. Reconstruction of arbitrary QE Bravais lattices and recovery of complete relaxation trajectories remain outside the verified scope. If the available structural information is insufficient to determine atomic coordinates unambiguously, the parser should report an explicit error.

## 2.5. Desktop user interface and interaction model

Figure 2 shows the VQViP structure workspace with a 96-atom Al–Fe–Nb–Ti–V structure loaded from a CIF file. The three-dimensional view displays the atoms, estimated bonds, and unit-cell boundaries. The atom table beneath the view lists the element and Cartesian coordinates of each atom. Users can rotate, pan, and zoom the structure and use the Display tab in the properties panel to adjust element colors, toggle atom labels and bonds, and set the number of cell repetitions along each lattice vector.

Selecting an atom in the three-dimensional view highlights its corresponding row in the atom table, where its coordinates can be inspected and edited in either Cartesian or fractional form. The measurement tools report the distance between two selected sites in ångströms or the angle formed by three sites in degrees, with the second site as the vertex. For periodic structures, these measurements use the coordinates of the specific atomic images selected in the view. Users can also construct an editable supercell and export the displayed structure as a PNG image.

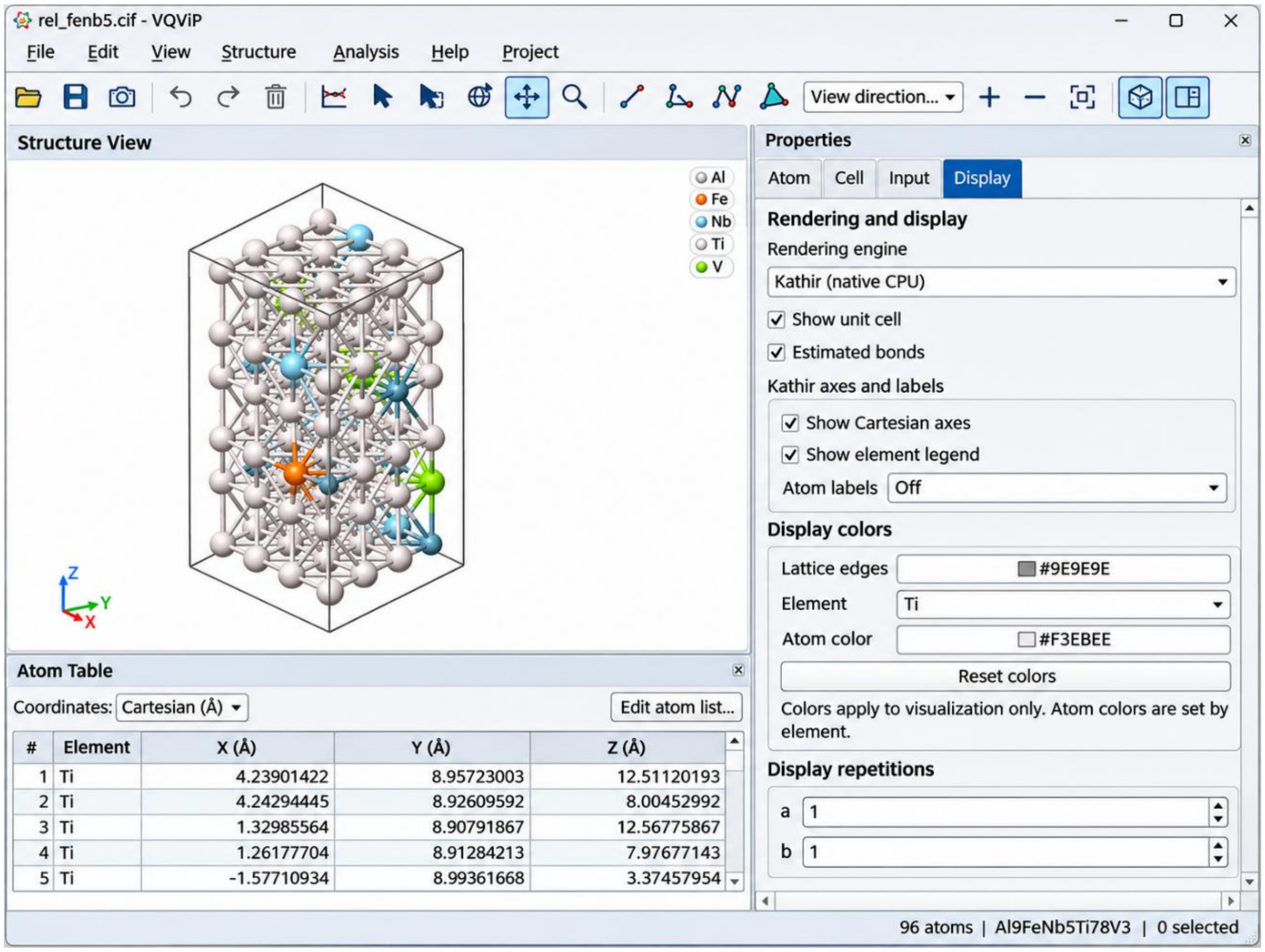

| # | Element | X (Å) | Y (Å) | Z (Å) |
|---|---|---|---|---|
| 1 | Ti | 4.23901422 | 8.95723003 | 12.51120193 |
| 2 | Ti | 4.24294445 | 8.92609592 | 8.00452992 |
| 3 | Ti | 1.32985564 | 8.90791867 | 12.56775867 |
| 4 | Ti | 1.26177704 | 8.91284213 | 7.97677143 |
| 5 | Ti | -1.57710934 | 8.99361668 | 3.37457954 |

***Figure 2.*** *GUI of VQViP illustrating the 3D visualization of a 96-atom $Al_9FeNb_5Ti_{78}V_3$ alloy structure. The interface integrates an interactive structural visualization workspace, an atomic coordinate table, and a property panel with customizable visualization settings, including unit-cell boundaries, bond representations, Cartesian axes, elemental legends, atomic colors, and lattice repetitions.*

## 2.6. Representative crystal and molecular structures

**Figure 3** illustrates how the structure viewer represents different atomic arrangements and measures local geometry. In the top row, rutile $TiO_2$ illustrates the coordination of oxygen around titanium, while graphite shows the stacking of carbon layers within the unit cell. The molecular example shows a disulfide (S–S) linkage connecting two aromatic rings.

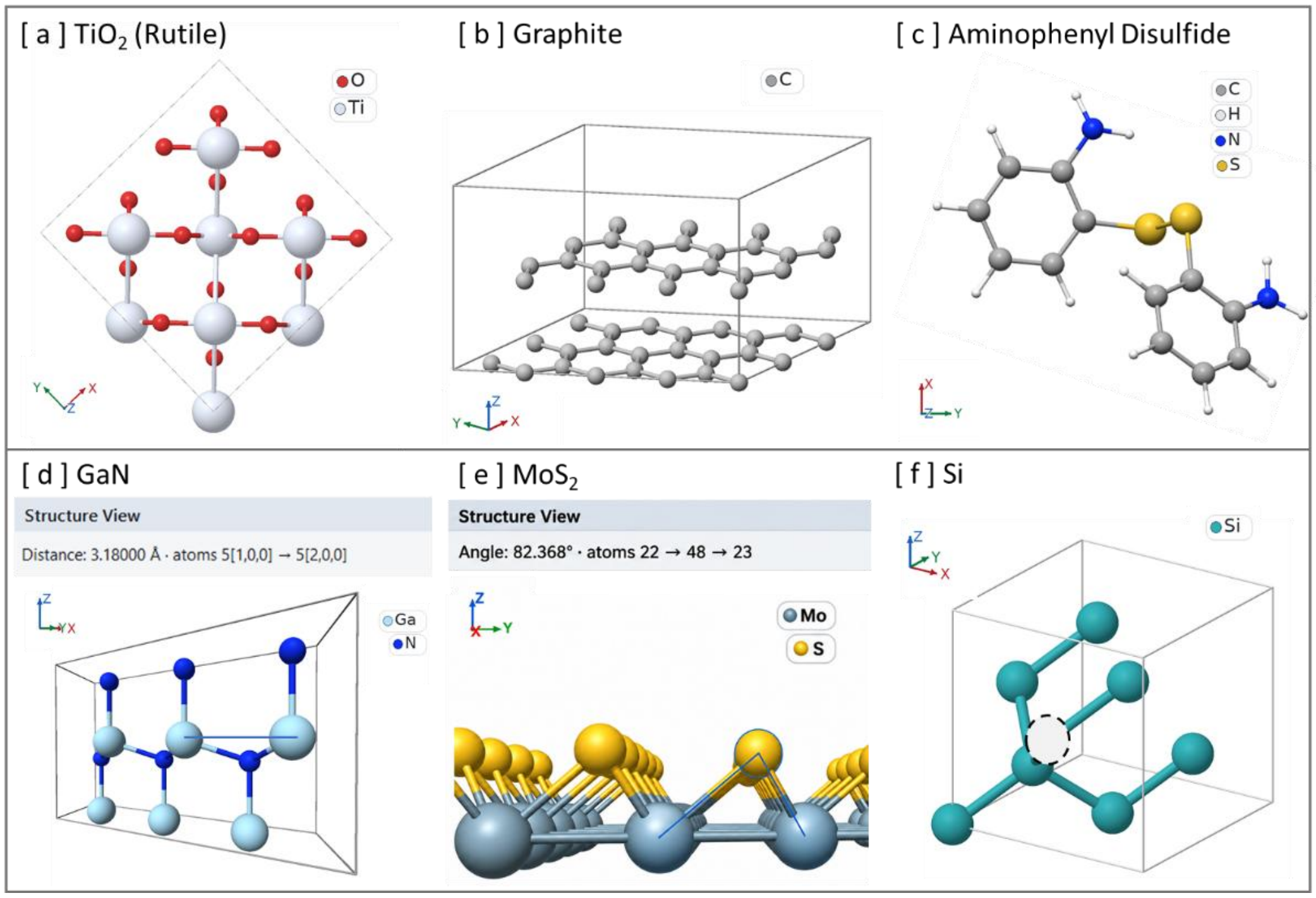

***Figure 3. Representative atomic structure visualizations and geometrical analysis using VQViP:*** *(a) rutile $TiO_2$, (b) graphite, (c) aminophenyl disulfide molecule, (d) GaN structure illustrating interatomic distance measurement (3.18 Å), (e) $MoS_2$ structure demonstrating bond-angle measurement (82.368°), and (f) silicon crystal structure illustrating defective site.*

The lower row illustrates how the choice of atomic sites determines the quantity measured. In GaN, atom 5 is selected in two adjacent periodic images, displaced by one lattice translation along the ‘a’ direction. The reported distance of 3.180 Å therefore corresponds to that lattice translation. In the $MoS_2$ example, atoms 22, 48, and 23 define an angle of 82.368°, with atom 48 at the vertex. The silicon example uses a dashed circle to mark a site for inspection of its local environment.

These examples illustrate structural display and site selection. Independent validation of the parser would require comparing the lattice vectors, atomic species, fractional coordinates, and site counts with those in the corresponding reference files.

## 3. Data Plotting and Analysis

VQViP provides a plotting workspace for examining electronic structure data from VASP and QE calculations. Users can plot band energies along a reciprocal-space path or examine the distribution of electronic states using total DOS and PDOS plots. **Figure 4** illustrates the workspace with a total DOS curve plotted as a function of energy relative to the Fermi level, marked by the vertical dotted line at 0 eV. The controls alongside the plot allow users to adjust the axis limits, set the energy reference, and select spin channels. Both the figure and the underlying numerical data can be exported from the workspace. **Figure 5** illustrates a second workflow in which tabulated carbon ($p$)-PDOS data are imported into the general plotting workspace. Here, the user selects the Fermi-referenced energy column ($E_F$) as the horizontal axis and plots the total ($p$) contribution together with its ($p_x$), ($p_y$), and ($p_z$) components. The worksheet below the plot allows users to inspect the numerical values, while the series controls let them select individual orbital contributions for comparison.

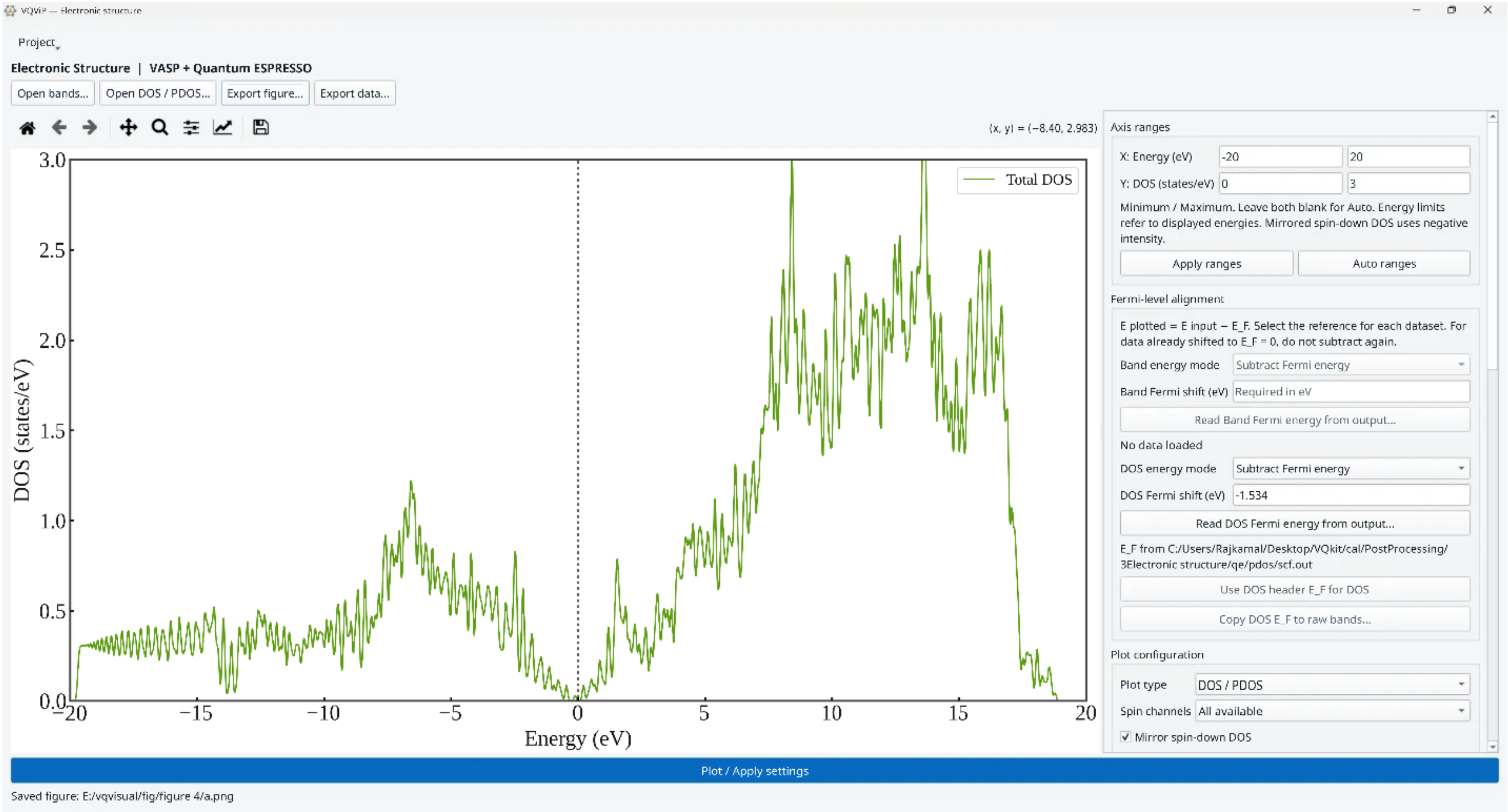

***Figure 4.*** *VQViP electronic structure workspace showing the TDOS, green curve as a function of energy relative to the Fermi level. The vertical dotted line marks ($E_F=0$) eV. The right-hand panel provides controls for adjusting axis ranges, setting the Fermi-level reference, and selecting spin channels.*

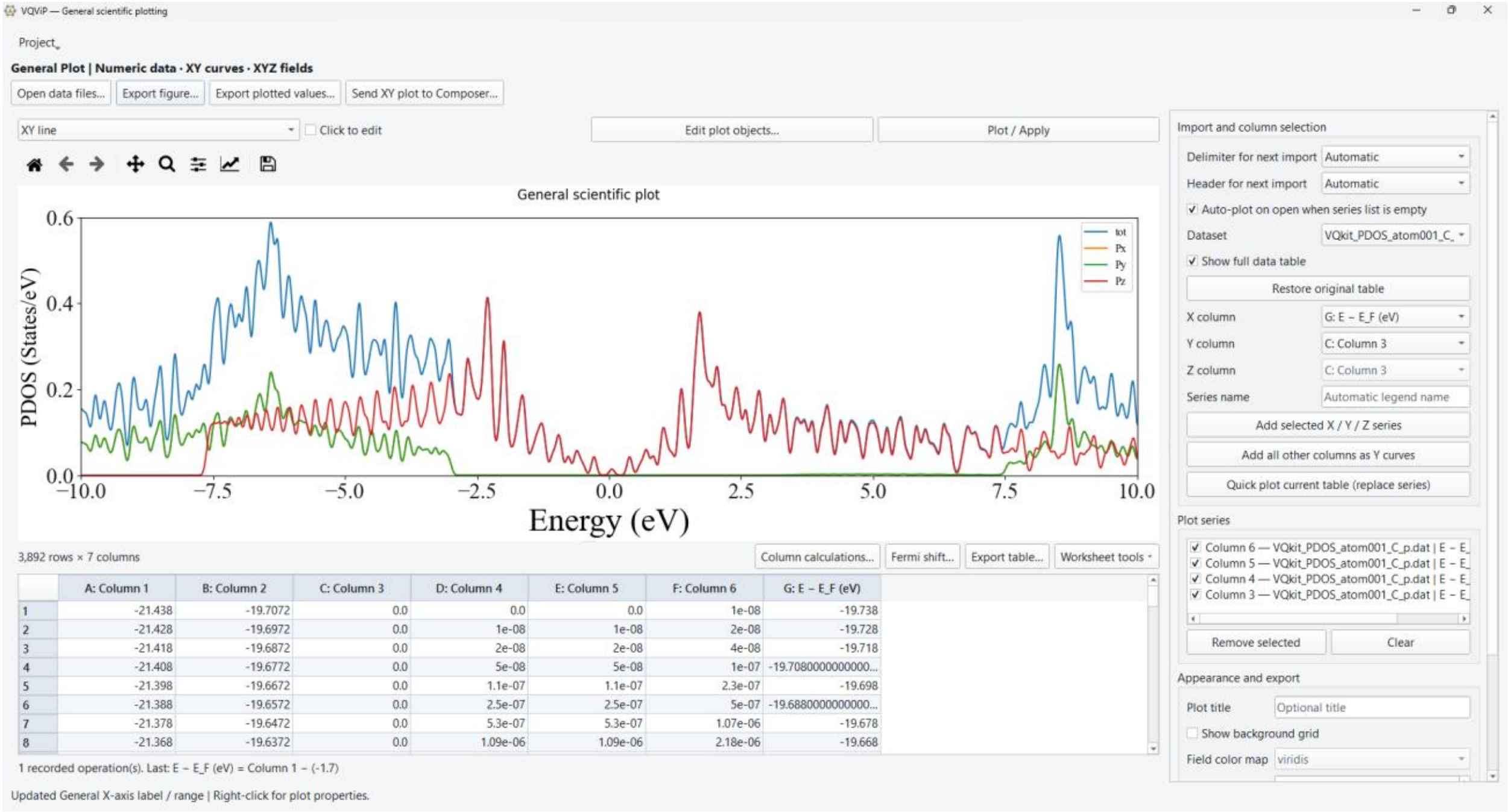

| | A: Column 1 | B: Column 2 | C: Column 3 | D: Column 4 | E: Column 5 | F: Column 6 | G: E − E_F (eV) |
| --- | --- | --- | --- | --- | --- | --- | --- |
| 1 | -21.438 | -19.7072 | 0.0 | 0.0 | 0.0 | 1e-08 | -19.738 |
| 2 | -21.428 | -19.6972 | 0.0 | 1e-08 | 1e-08 | 2e-08 | -19.728 |
| 3 | -21.418 | -19.6872 | 0.0 | 2e-08 | 2e-08 | 4e-08 | -19.718 |
| 4 | -21.408 | -19.6772 | 0.0 | 5e-08 | 5e-08 | 1e-07 | -19.7080000000000... |
| 5 | -21.398 | -19.6672 | 0.0 | 1.1e-07 | 1.1e-07 | 2.3e-07 | -19.698 |
| 6 | -21.388 | -19.6572 | 0.0 | 2.5e-07 | 2.5e-07 | 5e-07 | -19.6880000000000... |
| 7 | -21.378 | -19.6472 | 0.0 | 5.3e-07 | 5.3e-07 | 1.07e-06 | -19.678 |
| 8 | -21.368 | -19.6372 | 0.0 | 1.09e-06 | 1.09e-06 | 2.18e-06 | -19.668 |

***Figure 5.*** *VQViP’s general plotting workspace showing the $C_p$- PDOS as a function of energy relative to the Fermi level. The curves represent the total (p) contribution (blue) and its $p_x$ (orange), $p_y$ (green), and $p_z$ (red) components. The worksheet below the plot displays the numerical data, and the right-hand panel provides controls for selecting columns and managing the plotted curves.*

VQViP was used to examine the electronic structure of graphene and visualize the redistribution of electron density upon Li adsorption. In **Figure 6** panel (a), the valence and conduction bands meet at the Fermi level and disperse approximately linearly on either side of the crossing, a characteristic feature of $\pi$ bands of graphene. The carbon-PDOS in panel (c) complements this result. The DOS approaches zero at the Fermi level, and the states immediately above and below it are dominated by carbon ($p_z$) orbitals, consistent with the out-of-plane character of the $\pi$ states. Panel (b) shows how Li adsorption perturbs the local electron density. Electron accumulation (yellow) extends into the region between Li and the graphene sheet, while electron depletion (cyan) occurs near the carbon atoms beneath the adsorbate.

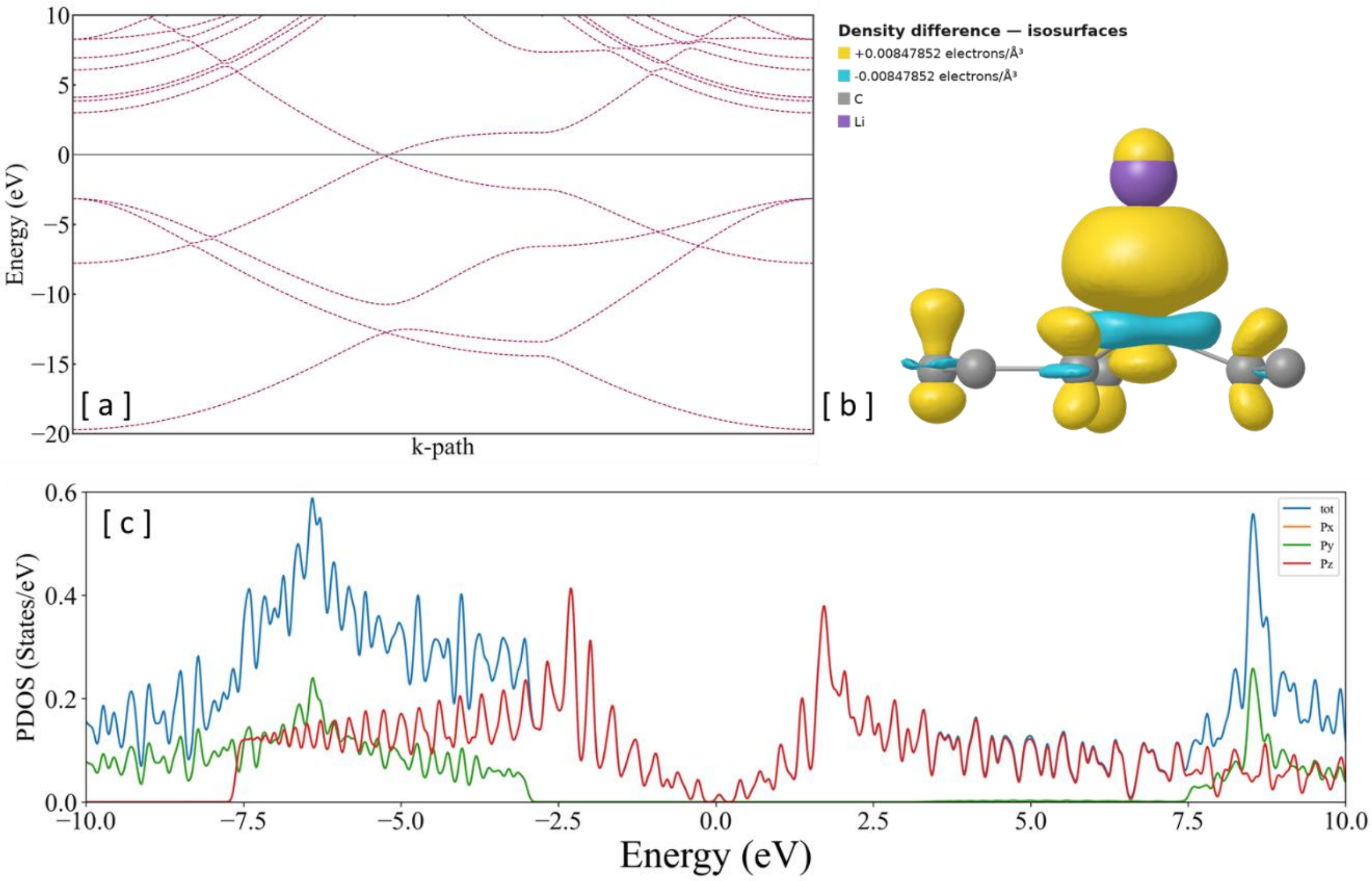

***Figure 6.*** *Electronic structure plotting using VQViP. (a) Graphene unitcell band structure along the selected* k-path*. The horizontal line marks the Fermi level at 0 eV. (b) Side view of the charge-density difference for Li adsorbed on graphene. Yellow and cyan isosurfaces indicate electron depletion by Li and electron accumulation by surface carbon atoms at isosurface values of* $\pm 0.00848\ e\ Å^{-3}$*. Gray and purple spheres represent C and Li atoms, respectively. (c) Carbon-PDOS showing the total projection and the contributions from the* $(p_x)$*,* $(p_y)$*, and* $(p_z)$ *orbitals.*

## 4. Conclusions

VQViP integrates 3D atomic structure visualization and two-dimensional scientific plotting in a single desktop application for VASP and QE calculations. The visualization workspace uses the *Kathir* rendering engine to display atomic structures, coordination polyhedra, and volumetric isosurfaces. Users can edit atomic coordinates, construct supercells, measure bond lengths and angles, and examine charge redistribution around selected sites. The plotting workspaces allow users to generate electronic band structures and DOS plots directly from supported calculation outputs or to plot selected columns from tabulated datasets. Axis ranges, energy references, curves, labels, and legends can be adjusted interactively. Structural images and numerical plots can then be arranged in a common figure and exported at high resolution. By bringing these capabilities together, VQViP enables researchers to relate features in calculated properties to the underlying atomic arrangement and present both views in the same publication figure.

## Declaration of competing interest

Authors declare that they have no known competing financial interests or personal relationships that could have appeared to influence the work reported in this paper.